\documentclass[aps,prb,amsmath,amssymb,reprint]{revtex4-2}

\usepackage[utf8]{inputenc}
\usepackage{graphicx}
\usepackage{dcolumn}
\usepackage{bm}
\usepackage[hidelinks]{hyperref}
\usepackage{newtxtext,newtxmath}

\begin{document}

\title{Quantum Monte Carlo calculation of critical temperature of flat-band superconductivity in the Lieb-lattice Hubbard model}

\author{Jicheol Kim}
\affiliation{Department of Physics and Photon Science, Gwangju Institute of Science and Technology, Gwangju 61005, Republic of Korea}

\author{Dong-Hee Kim}
\email{dongheekim@gist.ac.kr}
\affiliation{Department of Physics and Photon Science, Gwangju Institute of Science and Technology, Gwangju 61005, Republic of Korea}

\begin{abstract}
We investigate a superconducting transition in the attractive Hubbard model on the Lieb lattice at the half-filled flat band with linear band touching. Using the determinant quantum Monte Carlo simulations, we estimate the Berezinskii-Kosterlitz-Thouless (BKT) transition temperature for the onsite interaction $|U|=1$ based on the universal relation with the superfluid weight. We also perform a finite-size scaling analysis of the pair-field structure factor, examining its consistency with the BKT transition. Our estimate of the transition temperature $T_c \approx 0.032$ exhibits notable differences from previous static and dynamical mean-field estimates, implying a significant role of quantum fluctuations near the onset of superconductivity in this gapless flat-band system.
\end{abstract}

\maketitle

\section{Introduction}\label{sec1}

Flat-band superconductors have attracted much attention because of 
their peculiar multi-band characteristics that has not seen 
in dispersive-band superconductors and the relevance to experimentally 
realized twisted two-dimensional materials~\cite{Torma2022, Leykam2018, Yu2025}. 
The Bardeen-Cooper-Schrieffer theory for a conventional
\textit{s}-wave superconductivity in a system with a single dispersive band
predicts that the critical temperature $T_c$ proportional to  
$\exp(-1/|U|\rho(E_F))$ with the density of states $\rho(E_F)$ at the Fermi level $E_F$
for an effective attractive interaction strength $U$. On the other hand,
previous mean-field calculations on flat-band models found that the critical
temperature of the Cooper pair formation is linearly proportional
to $|U|$~\cite{Heikkila2011, Khodel1990, Kopnin2011, Torma2018}. 
Although a flat band implies diverging effective mass of a particle,
any finite strength of interactions is relevant in this extremely narrow band,
causing interplay between interactions and multiband effects.
It is now well understood in a mean-field picture that the superfluid weight
can be finite even for an isolated flat band, which is separated from the other bands
with large energy gaps,
due to the quantum geometric contributions~\cite{Peotta2015, Peotta:ENFI25, Rossi2021}.

The characteristic linear dependence of $T_c \propto |U|$ for an isolated flat band
has been demonstrated beyond the mean-field level by recent quantum Monte Carlo (QMC)
calculations for nearly-flat topological bands~\cite{Hofmann2020, Peri2021}
as well as topologically trivial isolated flat bands~\cite{HerzogArbeitman2022}.   
In addition, a previous study in the $\pi$-flux model
with topological bands~\cite{Verma2021} found quantitatively similar
values of the superfluid weight between the QMC estimate
at finite temperature~\cite{Hofmann2020} and the mean-field estimate 
at zero temperature, despite the lack of quantum fluctuations
in the mean-field calculations. 
While assessing quantum fluctuations in flat-band superconductivity
needs extensive investigation across various system settings,
we focus on a particular case with a flat band that touches
dispersive bands with zero gap and attempt to see whether
the critical temperature exhibits a pronounced influence of quantum
fluctuations in the determination of the critical temperature. 

In this paper, we consider the attractive Hubbard model on 
the unmodified Lieb lattice with uniform hopping strength 
that produces a gapless flat band.
The Lieb lattice is one of the minimal bipartite lattice models accommodating
a flat band in two dimensions, which has been extensively studied 
as a host of flat-band ferromagnetism~\cite{Tasaki1998} and
superconductivity~\cite{Torma2022, Yu2025}.
Previous studies on the Lieb-lattice Hubbard model reported estimates of 
the critical temperature for a range of interactions and gap-tuning parameters. 
For $|U|=1$ and the half-filled flat band with band touching,
which we consider in the present study, the mean-field (MF)
and dynamical mean-field theory (DMFT) calculations reported
$T_c^\mathrm{(MF)} \approx 0.06$~\cite{Julku2016, Huhtinen2022} and
$T_c^\mathrm{(DMFT)} \approx 0.047$~\cite{Penttila2025}, 
implying that the local quantum fluctuations included in the DMFT
may have caused the observed difference in $T_c$. 
Note that the previous QMC study in the Lieb-lattice Hubbard model~\cite{Iglovikov2014}
focused on $|U| \ge 4$ near the Bose-Einstein condensation
regime and did not estimate a transition temperature.

Here, we employ the determinant quantum Monte Carlo (DQMC) method 
to estimate $T_c$ from measurements of the superfluid weight. 
It turns out that our DQMC estimate of $T_c = 0.032(1)$ is 
considerably different from the MF result and also lower than the DMFT result. 
We verify the characteristic scaling behavior of the Berezinskii-Kosterlitz-Thouless 
transition with the pair-field structure factor. The comparison between 
our DQMC estimate of $T_c$ and the previous DMFT and MF results 
suggests that quantum fluctuations may play a significant role 
near the onset of flat-band superconductivity and should thus 
be properly accounted for in the computation of $T_c$ in a system with a gapless flat band.

\section{Model and Methods} \label{sed:method}

\begin{figure}
    \centering
    \includegraphics[width=1.0\linewidth]{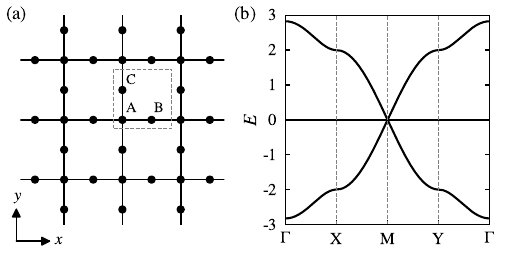}
    \caption{(a) Lieb lattice geometry and (b) band structure. A box with dashed lines in (a) indicates a unit cell of three sublattice sites. The band structure is for the tight-binding model with uniform and symmetric hopping strength producing a flat band with zero gap.}
    \label{fig1}
\end{figure}

The attractive Hubbard model with the half-filled flat-band
on the Lieb lattice is described by the Hamiltonian
\begin{align} \label{eq:hubbard}
    \hat{H} &= -t\sum_{\sigma \in \{\uparrow, \downarrow\}} 
    \sum_{\langle \mathbf{r}, \mathbf{r}^\prime \rangle}
    \left(\hat{c}^\dagger_{\mathbf{r},\sigma} \hat{c}_{\mathbf{r}^\prime,\sigma}
    + \mathrm{h.c.} \right) \nonumber \\
    &- |U| \sum_{\mathbf{r}} \left(\hat{n}_{\mathbf{r},\uparrow} - \frac{1}{2}\right)
    \left(\hat{n}_{\mathbf{r},\downarrow} - \frac{1}{2}\right) ,
\end{align}
where $\hat{c}^\dagger_{\mathbf{r},\sigma}$ ($\hat{c}_{\mathbf{r},\sigma}$)
creates (annihilates) a fermionic particle with spin $\sigma$
on a site at $\mathbf{r}$, and the summation
$\sum_{\langle \mathbf{r}, \mathbf{r}^\prime \rangle}$ runs over
the nearest-neighbor sites positioned at $\mathbf{r}$
and  $\mathbf{r}^\prime$.
The onsite interaction strength is fixed at $|U| = 1t$.
The hopping strength $t$ and the Boltzmann constant $k_B$ 
are set to be unity.
The hopping strength is used as an energy unit
and omitted throughout this paper.

The geometry of the Lieb lattice is displayed in Fig.~\ref{fig1}(a).
The unit cell is composed of three sublattice sites,
$A$, $B$, and $C$ as denoted in Fig.~\ref{fig1}(a), 
positioned with equal lattice spacing which we set
to be $0.5$. The length of lattice transition vectors 
in $x$ and $y$ directions are set to be unity, and thus
in the system of $L \times L$ unit cells with $3L^2$ sites 
has the volume of $L^2$.
Figure~\ref{fig1}(b) illustrates the noninteracting
band structure for uniform and isotropic hopping strength
that we consider in this work. 
The flat band exists at energy $E = 0$, and the upper and lower
dispersive bands linearly touch the flat band at $\mathbf{M} = (\pi, \pi)$.

We employ the determinant quantum Monte Carlo (DQMC) method
\cite{Blankenbecler1981, Hirsch1983, Hirsch1985, White1989}
to probe the superconducting transition in this system.
We set the chemical potential to be zero, fixing the particle
density at the half-filling, corresponding to a half-filled 
flat band under the particle-hole symmetry.
Using an open-source package~\cite{Wang2023, DQMCframework}
for DQMC calculations, we compute the superfluid weight and
the $s$-wave pair-field structure factor. 
In our DQMC calculations, the imaginary-time interval $\Delta\tau$ is
fixed at $1/8$ for all temperatures and system sizes examined.
We start our measurements typically after $50000$ thermalization steps
and perform measurements during the period of $15000$ lattice sweeps
for each random walker generated in our machine of $8$ CPU cores.

\section{Results and Discussion}\label{sec:result}

\subsection{Superfluid weight and critical temperature}

In the linear response theory with the Kubo formula \cite{Scalapino1992, Scalapino1993},  the superfluid weight $D^s_{xx}$ for a twisted boundary
condition applied to the $x$ direction is written as
\begin{equation} \label{eq:Ds}
    D^s_{xx} = -K_x - \Lambda_{xx}(q_x = 0, q_y \to 0, i\omega_m = 0), 
\end{equation}
where the first and second terms represent the diamagnetic and paramagnetic
responses, respectively. The first term with $K_x \equiv \langle \hat{k}_x \rangle / L^2$ is given
by the operator,
\begin{equation}
    \hat{k}_x = -t \sum_{\mathbf{r},\sigma} \left(
    \hat{c}^\dagger_{\mathbf{r}+\delta\mathbf{x},\sigma} \hat{c}_{\mathbf{r},\sigma} + 
    \hat{c}^\dagger_{\mathbf{r},\sigma} \hat{c}_{\mathbf{r}+\delta\mathbf{x},\sigma}
    \right) \,,
\end{equation}
where $\delta\mathbf{x}$ denotes the displacement vector associated
with the $x$-oriented bonds. This quantity can be straightforwardly
computed by measuring equal-time Green's functions in the DQMC simulations.

The second term is expressed as the Fourier transformation of
the current-current correlation function,
\begin{align} \label{eq:Lambda}
   \Lambda_{xx}(\mathbf{q}, i\omega_m=0) =& \frac{1}{L^2} 
   \sum_{\mathbf{r}, \mathbf{r}^\prime}
   \int_0^\beta \mathrm{d}\tau\, \cos\left[\mathbf{q} \cdot (\mathbf{r} - \mathbf{r}^\prime) \right]\, \nonumber \\
   & \times \left\langle \hat{j}_x^p(\mathbf{r},\tau) \hat{j}_x^p(\mathbf{r}^\prime, 0) \right\rangle\,,
\end{align}
where inverse temperature $\beta = 1/T$, and the current operator
$\hat{j}_x^p(\mathbf{r},\tau) = e^{\hat{H}\tau} \hat{j}_x^p(\mathbf{r}) e^{-\hat{H}\tau}$ with
\begin{equation}
    \hat{j}_x^p(\mathbf{r}) =
    it \sum_{\sigma} 
    \left( 
    \hat{c}^\dagger_{\mathbf{r}+\delta\mathbf{x},\sigma}
    \hat{c}_{\mathbf{r}, \sigma}  -
    \hat{c}^\dagger_{\mathbf{r}, \sigma}
    \hat{c}_{\mathbf{r}+\delta\mathbf{x},\sigma} 
    \right).
\end{equation}
The evaluation of $\langle \hat{j}_x^p(\mathbf{r},\tau) \hat{j}_x^p(\mathbf{r}^\prime, 0) \rangle$ requires 
the measurement of unequal-time Green's functions, which takes considerably
longer time than for the first term that can be computed with
the equal-time Green's functions.

\begin{figure}
    \centering
    \includegraphics[width=1.0\linewidth]{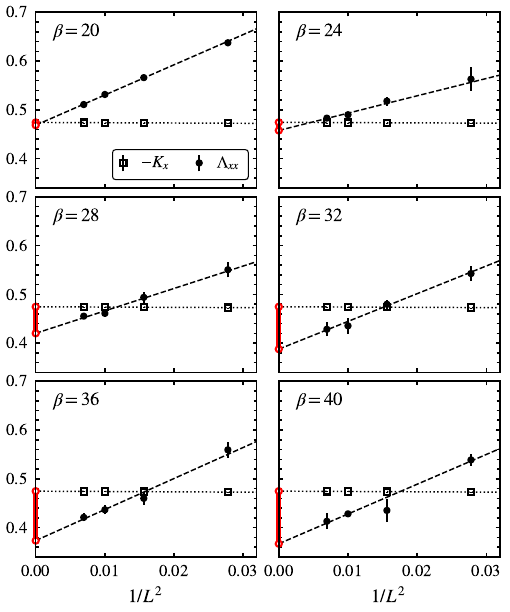}
    \caption{Finite-size behavior of the diamagnetic ($K_{x}$) and paramagnetic $(\Lambda_{xx})$ contributions to the superfluid weight at $U = 1$. The value of inverse temperature $\beta$ is specified at each panel. The length of the bar on the $y$-axis indicate the magnitude of the superfluid weight after the extrapolation to the thermodynamic limit.}
    \label{fig2}
\end{figure}

The expression of the superfluid weight in Eq.~(\ref{eq:Ds}) requires 
the extrapolation of $\Lambda_{xx}(q_y) \equiv \Lambda_{xx}(0, q_y, 0)$
to the limit of $q_y \to 0$.
Figure~\ref{fig2} displays our finite-size estimates
of $-K_x$ and  $\Lambda_{xx}(q_y)$, where the latter is measured
at the lowest quasi-momentum $q_y = 2\pi/L$ in the system of $L\times L $ unit cells
under the periodic boundary conditions. 
It turns out that while the diamagnetic term, $-K_x$, does not vary
much with the system size $L$, the second paramagnetic term
$\Lambda_{xx}(q_y = 2\pi/L)$ exhibits rather strong system-size
dependence, indicating the necessity of systematic extrapolation
to the thermodynamic limit.
Our data points of $\Lambda_{xx}(2\pi/L)$ lie well on the line of 
$\Lambda_{xx}(2\pi/L) = \Lambda_{xx}(q_y \to 0) + a/L^2$, 
which allows us a reliable linear extrapolation.  
Note that the finite-size behavior in $\Lambda_{xx}(q_y = 2\pi/L)$ mainly 
originates from the current-current correlation function, not from the cosine factor.   

\begin{figure}
    \centering
    \includegraphics[width=1.0\linewidth]{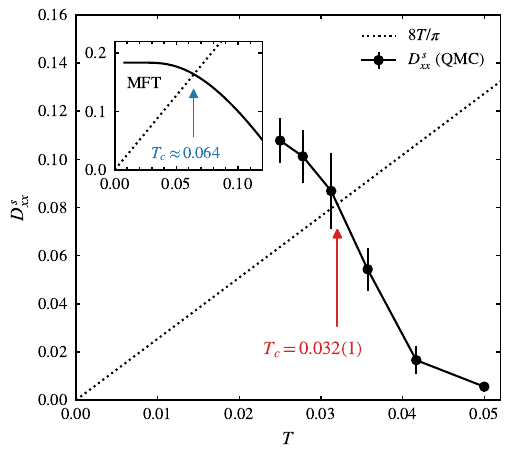}
    \caption{Determination of the transition temperature for $|U| = 1$. The crossing point between the data points of the superfluid weight $D^s_{xx}$ and the dotted line of $8T/\pi$ is identified to be the BKT transition temperature based on Eq.~(\ref{eq:NK}). The mean-field counter part in the inset is given for comparison.}
    \label{fig3}
\end{figure}

From the DQMC estimate of the superfluid weight examined for a range of $\beta$,
we determine the superconducting transition temperature $T_c$ 
based on the Nelsen-Kosterlitz (NK) criterion \cite{Nelson1977},
\begin{equation} \label{eq:NK}
    D_s(T_c) = \frac{8}{\pi} T_c\,,
\end{equation}
which is a universal relation that holds for the Berezinskii-Kosterlitz-Thouless (BKT) transition. 
Note that the coefficient in Eq.~(\ref{eq:NK}) is modified to be $8/\pi$ in accordance with the definition of the superfluid weight given in Eq.~(\ref{eq:Ds}),
following the convention of Refs.~\cite{Peotta2015, Julku2016}.  

Figure~\ref{fig3} indicates the determination of $T_c = 0.032(1)$
for $|U| = 1$, which is located at the intersection with the line of $8T/\pi$.
In the inset of Fig.~\ref{fig3}, we reproduces the previous mean-field
estimate of the superfluid weight $D^s_{xx}$~\cite{Julku2016, Huhtinen2022}, 
indicating $T_c^{\mathrm{(MF)}} \approx 0.064$, which turns out 
to be considerably higher than our DQMC estimate.
It is also notable that the DQMC estimate, $T_c = 0.032(1)$, obtained 
in the present study is even lower than the previous DMFT calculation 
result~\cite{Penttila2025}, $T_c^{\mathrm{(DMFT)}} \approx 0.047$. 
Since the mean-field theory freezes quantum fluctuations, and the DMFT
includes only the local fluctuations, 
the comparison with the DQMC result suggests that a role of quantum fluctuations
is nonnegligible in the superfluid weight at finite temperature,
significantly influencing the determination of $T_c$ in this Lieb-Lattice 
Hubbard model with dispersive bands touching a flat band. 

In the present study, we have considered only the case with the band touching,
where the dispersive band could be a major source of fluctuations.
A related direction for future research is thus to separate
the fluctuations carried by particles in the flat band states
from the influence of the dispersive band.
Another future extension is to investigate how the role of quantum fluctuations
changes as $|U|$ increases toward the Bose-Einstein condensation regime.
In particular, a comparison between DQMC and DMFT, including its cluster variants,
would provide more detailed information on the role of quantum fluctuations
in interacting flat-band systems.

\subsection{Pair-field structure factor}

The pair-field structure factor \cite{Moreo1991, Paiva2004, Fontenele2022} provides a useful tool to examine the characteristic scaling property of the BKT transitions. The pair-field structure factor $P_s$ is equivalent to the Fourier transformation of the pair correlation function at zero frequency, which is given as 
\begin{equation}
P_s = \frac{1}{L^2}\langle \boldsymbol{\Delta}^\dagger \boldsymbol{\Delta}
    + \boldsymbol{\Delta} \boldsymbol{\Delta}^\dagger \rangle 
\end{equation}
with the pair-field operator
\begin{equation}
    \boldsymbol{\Delta}^\dagger = \sum_i \hat{c}_{i, \uparrow}^\dagger \hat{c}_{i,\downarrow}^\dagger\,. 
\end{equation}
This quantity can be estimated by measuring equal-time Green's functions. 
We use $P_s$ to examine the BKT finite-size scaling ansatz with the estimate of
$T_c = 0.032(1)$ that we have determined in Fig.~\ref{fig3}
based on the NK criterion. 

From the finite-size scaling form of the pair correlation function,
one can express the finite-size scaling ansatz for $P_s$ at large $L$ as 
\begin{equation} \label{eq:fss_Ps}
    P_s = L^{2-\eta} f(L/\xi) \,,
\end{equation}
where $\eta = 1/4$ at $T = T_c$, and $f(x)$ is a universal scaling function. 
The correlation length $\xi$ above the BKT transition temperature scales as 
\begin{equation}
    \xi \sim \exp\left(\frac{A}{\sqrt{T-T_c}}\right)\,,
\end{equation}
where $A$ is a nonuniversal constant. 
While the finite-size scaling analysis with Eq.(~\ref{eq:fss_Ps})
could also be used to locate $T_c$ when $L$ is large enough in principle,
we only examine this ansatz to verify the scaling behavior of
the expected BKT transition within our accessible systems of
size $L \le 12$.

\begin{figure}
    \centering
    \includegraphics[width=1.0\linewidth]{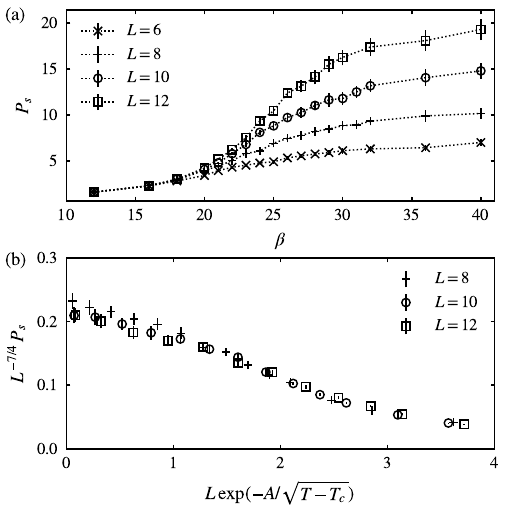}
    \caption{Finite-size scaling analysis for the BKT transition. (a) Pair-field structure factor $P_s$ is plotted as a function of inverse temperature $\beta$. (b) Finite-size scaling test of data collapse with the BKT exponent and the estimated $T_c = 0.032$. Equation~(\ref{eq:fss_Ps}) is examined with $A = 0.18$.  }
    \label{fig4}
\end{figure}

Figure~\ref{fig4}(a) displays $P_s$ as a function of inverse
temperature $\beta$ across the transition between high- and
low-temperature phases. 
At a small $\beta$ (high temperature), $P_s$ is small and
independent of the system size $L$, indicating the disordered phase
where the pair correlation is finite-ranged and does not grow as
the system size increases. On the other hand, the value of $P_s$
does not vary much at a large $\beta$ (low temperature) either,
which would eventually become a plateau 
as previously discussed in Ref.~\cite{Paiva2004}
fore the square-lattice Hubbard model.

We conduct the finite-size scaling analysis with $P_s$
in the intermediate temperature range of $20 < \beta < 1/T_c$ with $T_c = 0.032$.
Figure~\ref{fig4}(b) displays the test for data collapse with 
the finite-size scaling ansatz given in Eq.~(\ref{eq:fss_Ps}). 
We observe that the data points of $L = 10$ and $L = 12$ fall on 
roughly the same curve, supporting the characteristics of
the BKT transition. The data points of $L = 8$ deviate slightly 
from the curve of the larger $L$'s, which, however, is probably  
a finite-size artifact. The necessity of large-size systems
for the scaling test with $P_s$ has been emphasized in
previous works \cite{Paiva2004, Fontenele2022}. 
Although an access to $L > 12$ is challenging within our present
computing resource, a data set for a large $L$ would certainly 
lead to more concrete confirmation of the BKT transition.

\vspace{8mm}

\section{Summary and Outlook}

We investigated the superconducting transition in the attractive
Hubbard model on the Lieb lattice at the half-filled flat-band regime.
By employing the determinant quantum Monte Carlo method,
we obtained the estimate of the transition temperature $T_c = 0.032(1)$
at $|U| = 1$ from the superfluid density based on the Nelsen-Kosterlitz
criterion. The finite-size scaling test with the pair-field structure
factor and the estimate of $T_c$ was consistent with the scaling behavior
of the BKT transition.
Our estimate of $T_c$ showed notable differences from the mean-field
estimate $T_c^\mathrm{MF} \approx 0.064$ and the dynamical mean-field
estimate $T_c^\mathrm{DMFT} \approx 0.047$ reported
in previous studies~\cite{Julku2016, Huhtinen2022, Penttila2025}.
These differences suggest that quantum fluctuations may play a significant
role at finite temperature near the onset of the flat-band superconductivity
in the Lieb-Lattice Hubbard model with a flat band that touches dispersive
bands with zero gap.

We consider two directions for future study. First, since only $|U|=1$ was 
examined in this study, it needs to be extended to a wider range of $|U|$ 
to verify the characteristic behavior of the flat-band superconductivity. 
Second, the band-touching effects with the dispersive bands require 
further investigation. It is possible that the significant role of quantum 
fluctuations implied by our estimate of $T_c$ may be partly influenced 
by the dispersive bands. Therefore, it is worth investigating a flat-band system 
with tunable gaps between flat and dispersive bands to systematically examine 
how much the flat-band isolation is relevant to the manifestation of 
quantum fluctuations in flat-band superconductivity.

\begin{acknowledgments}
This work was supported by the Gwangju Institute of Science and Technology (GIST) research fund (Future-leading Specialized Research Project, 2026) and the Regional Innovation System \& Education(RISE) program through the (Gwangju RISE Center), funded by the Ministry of Education(MOE) and the (Gwangju Metropolitan City), Republic of Korea (2026-RISE-05-001).
\end{acknowledgments}

\bibliography{paper}

\end{document}